\documentclass[%
 reprint,
 amsmath,amssymb,
 aps,
 pra,
 superscriptaddress,
 superscriptemail,
 floatfix,
]{revtex4-2}

\usepackage{graphicx}
\usepackage{dcolumn}
\usepackage{bm}
\usepackage{hyperref}
\usepackage{orcidlink}

\begin{document}

\title{Continuity equation in quantum Zeno dynamics}

\author{Eric Sánchez-Llorente \orcidlink{0009-0004-1527-7456}}
\email{eric.sanchezll@fqa.ub.edu}
\affiliation{Departament de F\'isica Qu\`antica i Astrof\'isica,
Facultat de F\'{\i}sica, Universitat de Barcelona, 08028
Barcelona, Spain}
\affiliation{Institut de Ci\`encies del Cosmos de la Universitat de
Barcelona, ICCUB, 08028 Barcelona, Spain}

\author{Héctor Briongos-Merino \orcidlink{0009-0003-7859-6270}}
\email{hbriongos@fqa.ub.edu}
\affiliation{Departament de F\'isica Qu\`antica i Astrof\'isica,
Facultat de F\'{\i}sica, Universitat de Barcelona, 08028
Barcelona, Spain}
\affiliation{Institut de Ci\`encies del Cosmos de la Universitat de
Barcelona, ICCUB, 08028 Barcelona, Spain}

\date{\today}

\begin{abstract}
Frequent projective measurements confine the evolution of a quantum system to the measured subspace and also modify how probability flows within it. We derive the continuity equation obeyed by the probability density under quantum Zeno dynamics and apply it to a particle subject to position or momentum measurements. When the measurement projector commutes with the potential, the standard current survives and the wavefunction is confined by hard walls at the edges of the measured region. When it does not, a non-local source term transfers probability between distant points. Describing the measurement as indirect continuous monitoring, we further show that the Zeno timescale continuously tunes transport from local to non-local. We illustrate these results with numerical examples of a particle in a potential well and of measurement-enhanced tunneling through a barrier. The modified continuity equation provides a tool for analyzing measurement-based control of quantum transport.

\end{abstract}

\maketitle

\section{Introduction}

Frequent measurements slow down or freeze the evolution of a quantum system, the quantum Zeno effect \cite{misra_zenos_1977}, which has been observed in trapped ions \cite{itano_quantum_1990}, cold atoms \cite{fischer_observation_2001} and many other platforms \cite{facchi_quantum_2008}. When the measurement projects onto a multidimensional subspace, the system is not frozen but evolves inside it, which is known as quantum Zeno dynamics (QZD) \cite{facchi_quantum_2002, facchi_quantum_2008}; it has been realized experimentally with Bose--Einstein condensates \cite{schafer_experimental_2014} and Rydberg atoms \cite{signoles_confined_2014}. QZD has been characterized extensively at the level of the evolution operator. Frequent or continuous measurements, and equivalently strong continuous couplings or strong dissipation \cite{facchi_quantum_2002, zanardi_coherent_2014, popkov_effective_2018, burgarth_generalized_2019}, confine the state to the measured subspace, where it evolves under the projected generator $\hat\Pi\hat H\hat\Pi$ \cite{misra_zenos_1977, facchi_quantum_2008}. When the projector is sharp, the Zeno limit also selects the boundary conditions of this generator, such as the Dirichlet conditions that appear at the edges of a spatially measured region \cite{facchi_zeno_2001, facchi_quantum_2008}. When the measured subspace is moved in time, the state is dragged along with it \cite{aharonov_meaning_1980, hacohen-gourgy_incoherent_2018, lewalle_optimal_2024, campo_shortcuts_2026}. These results establish where the state can evolve and which generator governs it, but not how probability flows inside the measured subspace.

This question becomes relevant when the measured observable does not commute with the Hamiltonian. Repeated measurements of momentum can transfer a wavepacket between distant regions of a potential well \cite{porras_teleportation_2024} or push it through a classically forbidden barrier \cite{porras_enhanced_2022}. In both cases the density changes in a way that the usual probability current cannot account for, as already noted in Ref.~\cite{porras_teleportation_2024}. The standard continuity equation in one dimension
\begin{equation}
\label{eq:continuity}
    \frac{\partial |\psi(x,t)|^2}{\partial t} +\partial_x j(x,t)  =0\; ,
\end{equation}
with the probability current
\begin{equation}
\label{eq:current}
    j=\frac{\hbar}{2mi}(\psi^* \partial_x\psi - \psi \partial_x \psi^*)\; ,
\end{equation}
breaks down, and $j$ is no longer the only term driving the probability density. Similar violations of local probability conservation are known for Schr\"odinger equations with non-local kinetic or potential terms \cite{modanese_time_2018}, and the Schr\"odinger current also fails to describe the short-time propagation of the discontinuous states created by position measurements \cite{marchewka_path_2000}.

In this work we derive the explicit form of the continuity equation for systems under continuous projective measurements and under indirect continuous monitoring. Applying this framework to the teleportation and tunneling setups of Refs.~\cite{porras_teleportation_2024, porras_enhanced_2022}, now in the continuous-measurement limit, we find that a non-local source term accounts for almost all of the transferred probability. Describing the measurement as indirect continuous monitoring \cite{caves_quantum_1987, jacobs_straightforward_2006, wiseman_quantum_2009}, which leads to a Lindblad master equation, we further show that the Zeno timescale continuously interpolates between free and projected dynamics and controls the balance between local and non-local transport. The paper is organized as follows. Section~\ref{sec:projective} is devoted to direct projective measurements, with position and momentum measurements as examples. Indirect monitoring is discussed in Section~\ref{sec:indirect}. Section~\ref{sec:sourcesink} analyses the structure of the source/sink term. Finally, Section~\ref{sec:conclusions} presents the conclusions.

\section{Continuity equation for direct projective measurements}
\label{sec:projective}

In the limit of infinitely frequent projective measurements, the stroboscopic evolution of a system that is found in the accepted subspace is governed by a Schr\"odinger-like equation with an effective Hamiltonian that incorporates the measurement projector (see Appendix~\ref{app:zeno} for the standard derivation of the Zeno limit). The evolution equation reads \cite{misra_zenos_1977, facchi_quantum_2008, campo_shortcuts_2026}
\begin{equation}
\label{eq:zeno_schrodinger}
    i\hbar\partial_t \psi = \underbrace{\left(\hat \Pi \hat H \hat \Pi + i\hbar [\dot{ \hat\Pi} , \hat\Pi  ]\right)}_{\hat H_{\hat \Pi}} \psi\; ,
\end{equation}
where $\hat \Pi$ is the projector onto the accepted outcome subspace, $\hat\Pi\psi=\psi$, and $\hat H_{\hat \Pi}$ is the Hermitian effective Hamiltonian of the system.
This effective Hamiltonian has two contributions: the first one is the projected physical Hamiltonian, while the second term accounts for a possible time dependence of the measured subspace and keeps the wavefunction in the instantaneous accepted subspace. It is the generator of parallel transport introduced by Kato \cite{kato_adiabatic_1950}, and it underlies Zeno dragging \cite{aharonov_meaning_1980, hacohen-gourgy_incoherent_2018, lewalle_optimal_2024, campo_shortcuts_2026}.

From the evolution equation, one obtains the probability continuity equation, with $(\hat H_{\hat\Pi}\psi)$ denoting the action of the effective Hamiltonian on the wavefunction,
\begin{equation}
\label{eq:continuity_general}
    \frac{\partial |\psi|^2}{\partial t} +\frac{i}{\hbar}\left(\psi^* \hat H_{\hat \Pi} \psi - \psi \left(\hat H_{\hat \Pi} \psi\right)^* \right) =0 \; ,
\end{equation}
or equivalently $\partial_t|\psi|^2=\frac{2}{\hbar}\operatorname{Im}\big(\psi^*\hat H_{\hat\Pi}\psi\big)$. 
In the following subsections we specify this equation for position and momentum measurements. In this work we focus on static projectors, and leave time-dependent accepted subspaces for future work.

\subsection{Continuity equation under position measurements}
\label{sec:positionmeasurement}
We specify Eq.~\eqref{eq:continuity_general} for a one-dimensional system with a spinless particle of mass $m$ that feels a potential $V(x)$ and under position measurement in the interval $[x_1, x_2]$. The corresponding projector operator in position representation is $\hat \Pi = \theta(x-x_1) - \theta(x - x_2)$ where $\theta(x)$ is the Heaviside function. The resulting continuity equation can be written in the usual form
\begin{equation}
\label{eq:continuitypositionjpi}
    \frac{\partial |\psi|^2}{\partial t} +\partial_x j_{\hat \Pi}  =0\,, 
\end{equation}
with the projected current
\begin{equation}
\label{eq:currentpositionpi}
    j_{\hat \Pi} =\frac{\hbar}{2mi}(\psi^* \hat \Pi\partial_x (\hat \Pi\psi) - \psi \hat \Pi \partial_x(\hat \Pi \psi^*))\, .
\end{equation}
Although Eq.~\eqref{eq:continuitypositionjpi} has exactly the form of Eq.~\eqref{eq:continuity}, the projector operators inside Eq.~\eqref{eq:currentpositionpi} strongly modify the behavior of the current. Rewriting the continuity in terms of the current of Eq.~\eqref{eq:current}, the continuity condition reads
\begin{equation}
\label{eq:continuityposition}
    \frac{\partial |\psi|^2}{\partial t} + \hat \Pi\partial_x j  = 0\, ,
\end{equation}
which is the usual continuity equation restricted to the accepted interval.
The boundary terms $j(x)[\delta(x-x_1)-\delta(x-x_2)]$ from differentiating $\hat\Pi$ vanish because the Zeno limit imposes Dirichlet conditions $\psi(x_1)=\psi(x_2)=0$ at all times~\cite{facchi_zeno_2001,facchi_quantum_2008}.
Therefore, under position measurement the usual Schr\"odinger continuity equation holds for $x_1 < x < x_2$, while outside the interval both sides vanish identically. 

\subsection{Continuity equation under momentum measurements}
\label{sec:momentummeasurement}
We now turn to momentum measurements, an instance of Zeno dynamics in which the usual continuity relation, Eq.~\eqref{eq:continuity}, is known to fail \cite{porras_enhanced_2022, porras_teleportation_2024}. We consider a spinless particle of mass $m$ in one dimension, trapped in a potential $V(x)$ and subject to a measurement that projects onto the wave-number interval $[k_1, k_2]$. In momentum space the projector acts multiplicatively, $\hat{\Pi} = \chi(k) \equiv \theta(k-k_1) - \theta(k- k_2)$, and it is independent of time. We analyze the evolution in both the position and the momentum representations, as each provides different information.

\subsubsection{Position representation}
In position space the momentum projector acts as an integral operator,
\begin{equation}
    (\hat \Pi \psi) (x) = \int _{-\infty}^\infty \mathcal{K}(x-x') \psi(x') dx'\; ,
\end{equation}
with the kernel
\begin{equation}
    \mathcal{K}(x-x') = \frac{e^{ik_2(x-x')}-e^{ik_1(x-x')}}{2\pi i (x-x')}\; .
\end{equation}

Unlike the position-measurement case, the potential $V(x)$ does not commute with the momentum projection operator. Consequently, the potential energy term does not vanish from the continuity equation, which becomes the integro-differential continuity equation
\begin{equation}
\label{eq:continuitymommeasurements}
    \frac{\partial |\psi|^2}{\partial t} + \partial_x j = S_V\; ,
\end{equation}
where $S_V$ is the source/sink term
\begin{equation}\label{eq:S_V}
    S_V = \frac{2}{\hbar} \operatorname{Im}\left( \psi^* \left(\hat{\Pi}\hat V \hat{\Pi} \psi\right) \right)\; .
\end{equation}

This term is non-local and modifies the spatial density distribution. Total norm conservation under Hermitian evolution implies $\int_{-\infty}^\infty \mathrm{d} x\,S_V(x,t)=0$ at all times. Moreover, the source can be written as the divergence of a non-local current, $S_V=-\partial_x J_V$, with
\begin{equation}
\label{eq:J_V}
    J_V(x,t)=-\frac{2}{\hbar}\,\operatorname{Im}\left[\int_{-\infty}^{x}\!\mathrm{d}y\int_{x}^{\infty}\!\mathrm{d}y'\;\psi^*(y)\,A(y,y')\,\psi(y')\right]\; ,
\end{equation}
where $A(y,y')=\langle y|\hat\Pi\hat V\hat\Pi|y'\rangle$. In this form, $J_V(x)$ is the net rate at which probability is transferred directly between points on either side of $x$ through the long-range kernel, without flowing through the points in between. Including this current, the continuity equation takes the conservative form $\partial_t|\psi|^2+\partial_x\left(j+J_V\right)=0$. We do not use this form in the numerical discussion below, because a non-local current lies beyond the usual concept of flow and would obscure the discussion.

\begin{figure}[tb]
    \centering
    \includegraphics[width=0.99\linewidth]{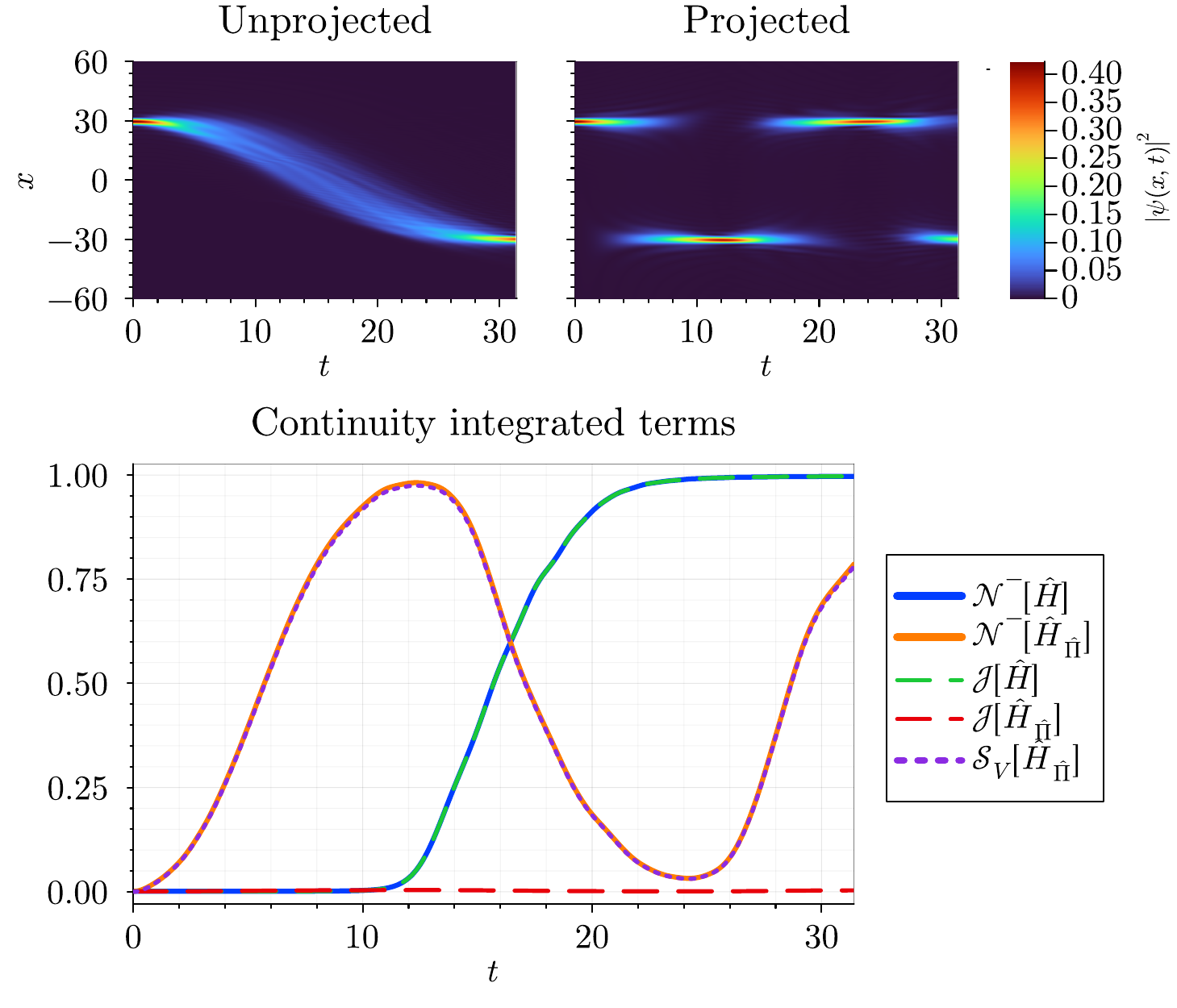}
    \caption{Evolution in the potential well under the unprojected Hamiltonian $\hat H$ and the projected Hamiltonian $\hat H_{\hat\Pi}$ (momentum measurement, $k\in[-\sqrt{2}, \sqrt{2}]$). Top panels: density $|\psi(x,t)|^2$. Bottom panel: terms of the continuity equation integrated over the negative half-line $x<0$, Eqs.~\eqref{eq:continuityintegrated}--\eqref{eq:continuityintegrated3}.}
    \label{fig:figure1}
\end{figure}

To illustrate a specific realization of such a system, we have numerically computed the evolution of an initial wavefunction $\psi(x, t=0)=(1/\pi)^{1/4}\exp\left[-(x-x_0)^2/2\right]$ in the potential well $V(x)=-V_0 \exp(-x^2/x_0^2)$, and we use units where $\hbar=m=1$ and $x_0=30$, $V_0=10$ (see Appendix~\ref{app:numerics} for specific details about the implementation). The accepted momentum range is $k\in[-\sqrt{2}, \sqrt{2}]$, which restricts the wavefunction momentum around the zero momentum point; the initial state is projected onto this window and renormalized before the evolution.  This is the setup analyzed in Ref.~\cite{porras_teleportation_2024}, with the difference that the Zeno evolution now corresponds to continuous projective measurements, the infinite-frequency limit of the discrete measurement scheme employed there. The density under the unprojected and projected evolutions is shown in Figure~\ref{fig:figure1}. Without measurements, the initial wavepacket moves to the opposite part of the well following a cosine-like trajectory, while its width changes during the process. In contrast, under the projected evolution the wavepacket stays at rest with constant width, vanishes from its initial position and reappears on the opposite side of the well, repeating this transfer with a shorter period than the unprojected oscillation, as described in Ref.~\cite{porras_teleportation_2024}. We focus here on the continuity relation.

To analyze and verify the relations between the different terms of Eqs.~\eqref{eq:continuity} and \eqref{eq:continuitymommeasurements}, we define the integrated quantities
\begin{align}
\label{eq:continuityintegrated}
    \mathcal{N}^{-}[*](t)&=\int_{-\infty}^0 \mathrm{d}x \; |\psi[*](x,t)|^2\\
    \mathcal{J}[*](t)&=-\int_0^t \mathrm{d}t' \; j[*](x=0, t')\\
    \mathcal{S}_V[*](t) &= \int_{-\infty}^0 \mathrm{d}x \; \int_0^t \mathrm{d}t' S_V[*](x, t') \; 
    \label{eq:continuityintegrated3}
\end{align}
where $j[*](x,t)$ is the usual current of Eq.~\eqref{eq:current}, evaluated on the state evolved with $*\in\{\hat H, \hat H_{\hat \Pi}\}$. The bottom panel of Figure~\ref{fig:figure1} shows these integrated quantities. In the unprojected evolution there is no source term and, as expected, the probability current alone changes the probability density. In contrast, in the projected evolution the source term dominates and transfers the density from one side of the well to the other, while the probability current through the center of the trap is almost negligible and accounts for only about $1\%$ of the total change.
With these quantities, the integrated continuity conditions read
\begin{align}
    \mathcal{N}^{-}[\hat{H}](t) - \mathcal{J}[\hat{H}](t) &= 0 \quad \mathrm{and}\\
    \mathcal{N}^{-}[\hat{H}_{\hat{\Pi}}](t) - \mathcal{J}[\hat{H}_{\hat{\Pi}}](t) &=  \mathcal{S}_V[\hat{H}_{\hat{\Pi}}](t)\; ;
\end{align}
where we used that the initial density on the negative half-line is negligible, $\mathcal{N}^{-}(0)\simeq 0$. Both relations are fulfilled to numerical accuracy in our simulations.

\subsubsection{Momentum representation}

A complementary approach is obtained with the study of probability continuity relation in momentum representation. In momentum space, the state is identified by $\tilde{\psi}(k,t) = \langle k | \psi(t) \rangle$, and the probability density in momentum space is given by $|\tilde{\psi}(k,t)|^2$. With the convention $\psi(x)=(2\pi)^{-1/2}\int\tilde\psi(k)e^{ikx}dk$, the position operator acts as $\hat x=i\partial_k$. In this representation the momentum projector acts multiplicatively,
\begin{equation}
    (\hat\Pi\tilde\psi)(k)=\chi(k)\,\tilde\psi(k), \qquad \chi(k)=\theta(k-k_1)-\theta(k-k_2)\; .
\end{equation}

Consequently, $\tilde\psi^*\hat\Pi\hat T\hat\Pi\tilde\psi=\chi(k)\,\hbar^2k^2|\tilde\psi|^2/2m$ is real and its contribution to the continuity equation vanishes identically for every $k$. Thus, probability transport is driven exclusively by the potential energy term $V(\hat{x}) = V\left(i\partial_k\right)$. For an analytic potential it can be formally Taylor-expanded as
\begin{equation}
     V\left(i\partial_k\right) = V(0) + \sum_{n=1}^{\infty}\frac{V^{(n)}(0)}{n!} i^n \partial_k^n \, .
\end{equation}
The constant $V(0)$ gives a real contribution and drops out. The continuity equation, valid for all $k$, can be written as
\begin{equation}
\label{eq:continuity_momentum}
    \frac{\partial |\tilde{\psi}|^2}{\partial t} + \hat\Pi\,\partial_k j_k = \hat\Pi\, \tilde S_V\; ,
\end{equation}
where the momentum probability current is defined by the quadratic term of the potential as
\begin{equation}
    j_k = \frac{V^{(2)}(0)}{2\hbar i}\left(\tilde{\psi}^* \partial_k \tilde{\psi} - \tilde{\psi} \partial_k \tilde{\psi}^*\right)\; ,
\end{equation}
and the source/sink term $\tilde S_V(k)$ contains the rest of the terms of the potential expansion,
\begin{equation}
    \tilde S_V = \frac{2}{\hbar} \sum_{\substack{n=1 \\ n \neq 2}}^\infty \frac{V^{(n)}(0)}{n!} \operatorname{Im}\left( \tilde{\psi}^* \, i^n \partial_k^n \tilde{\psi} \right) \, .
\end{equation}
In these expressions the derivatives are evaluated for $k_1<k<k_2$ and extended to the edges by one-sided limits, so that every term in Eq.~\eqref{eq:continuity_momentum} is defined on the whole $k$ axis. This prescription drops the singular terms generated by derivatives of $\chi(k)$ at the edges of the window; for a bounded potential, $\hat\Pi V\hat\Pi$ is a bounded operator and $\tilde\psi$ need not vanish at $k_{1,2}$, so the edge contributions must be kept in mind when the expansion is used close to $k_{1,2}$.
Note that the separation between $j_k$ and $\tilde S_V$ depends on the point around which $V$ is expanded. For a harmonic potential centred at the expansion point, $V^{(n)}(0)=0$ for all $n\neq2$, so $\tilde S_V=0$ and transport is entirely given by $j_k$. The momentum-space continuity equation then has exactly the form of Eq.~\eqref{eq:continuity}, with $x\leftrightarrow k$ and $\hbar/m\leftrightarrow V^{(2)}(0)/\hbar$, reflecting the position--momentum symmetry of the harmonic oscillator.

The term $\tilde S_V$ does not create or destroy probability, since each of its terms is a total derivative. Defining the $n$-th order current
\begin{equation}
    j_k^{(n)}=-\frac{V^{(n)}(0)}{n!}\,\frac{i^{\,n-1}}{\hbar}\sum_{m=0}^{n-1}(-1)^m\,\partial_k^m\tilde\psi^*\,\partial_k^{n-1-m}\tilde\psi\; ,
\end{equation}
which reproduces $j_k^{(2)}=j_k$, the source/sink term becomes $\tilde S_V=-\partial_k\sum_{n\neq2}j_k^{(n)}$. Defining the total current as the sum of each contribution, $J_k=\sum_{n\geq1}j_k^{(n)}$, Eq.~\eqref{eq:continuity_momentum} becomes
\begin{equation}
    \frac{\partial |\tilde{\psi}|^2}{\partial t} + \hat\Pi\,\partial_k J_k = 0\; .
\end{equation}

In contrast to the position representation, where the source can only be written as the divergence of the non-local current $J_V(x)$, each $j_k^{(n)}$ depends only on $\tilde\psi$ and its derivatives at the same $k$, so the total current $J_k(k)$ is a gradient expansion that can be naturally incorporated in the continuity relation. It is strictly local only when the series terminates, i.e., for a polynomial potential; for a general potential it involves derivatives of all orders and thus reflects the finite range of the convolution kernel $\tilde V(k-k')$ that represents $V(\hat x)$ in momentum space. The confinement to the measured window is guaranteed directly by the projector acting on $\partial_k J_k$, in analogy with the hard walls of the position-measurement case. 
 
\section{Continuity equation for indirect continuous monitoring}
\label{sec:indirect}
\begin{figure*}
    \centering
    \includegraphics[width=0.99\linewidth]{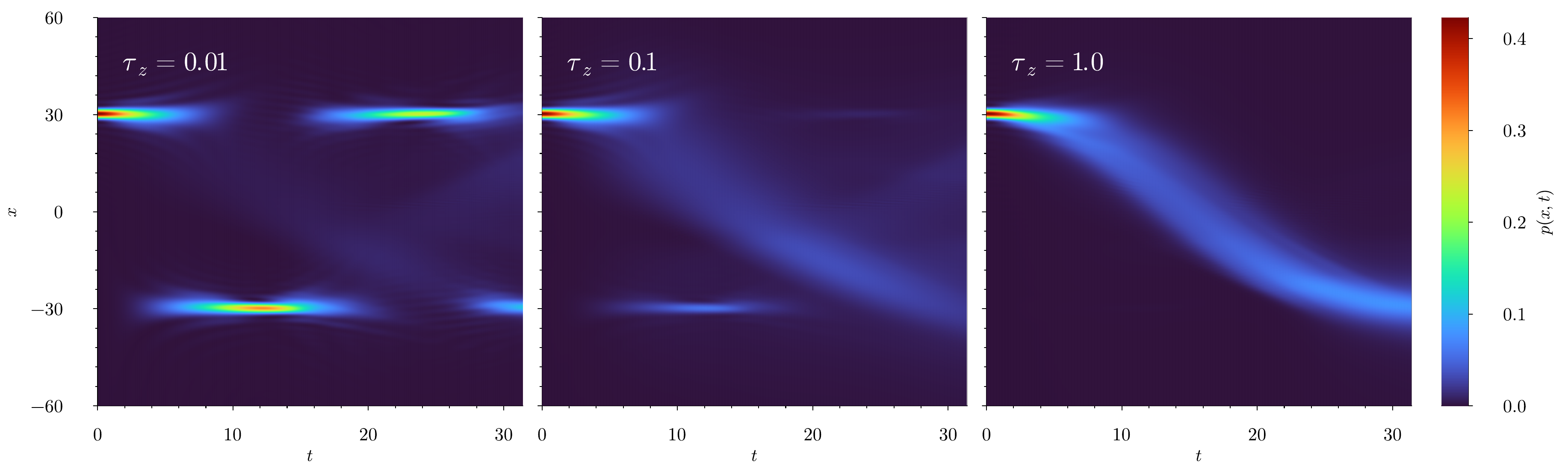}
    \caption{Probability density $p(x,t)=\langle x|\rho(t)|x\rangle$ for the setup of Sec.~\ref{sec:momentummeasurement} under continuous indirect monitoring of the momentum projector, $\hat A=\hat\Pi$ with $k\in[-\sqrt{2}, \sqrt{2}]$, for $\tau_z=0.01$, $0.1$ and $1$ (left to right). Small $\tau_z$ approaches the projected (Zeno) evolution, and large $\tau_z$ approaches the unprojected one.}
    \label{fig:placeholder2}
\end{figure*}

A complementary perspective on the quantum Zeno effect is obtained when the system is not measured directly, but is instead made to interact with an ancillary particle, which is the one that is measured \cite{breuer_theory_2002, wiseman_quantum_2009}. The combination of this entangling interaction and the subsequent projective measurement of the ancilla is known as a von Neumann measurement \cite{vonNeumann}. It gives an operational meaning to the measurement, it shows how the Zeno effect arises from a measurement of finite strength without interrupting the evolution \cite{caves_quantum_1987, gagen_continuous_1993, jacobs_straightforward_2006}, and it provides a direct route to the source term. A related model of non-selective, direction-sensitive measurements with probe particles was used in Ref.~\cite{porras_enhanced_2022}.

The indirect continuous monitoring setup is as follows. The \textit{system} particle is the object under study, described by the density matrix $\rho(t)$. An \textit{ancillary} particle, prepared in a known pure state $|\phi\rangle$, interacts with the system and is then measured; this is repeated with a fresh ancilla at each time step. Let $\hat{A}$ be the Hermitian observable of the system to be measured, taken dimensionless and with a discrete spectrum, and let $\hat{Q}$ and $\hat{P}$ be the position and conjugate momentum operators of the ancilla. The combined system evolves under $\hat{H}(t)=\hat{H}+\hat{H}_I(t)$, where $\hat{H}$ is the bare Hamiltonian of the system and $\hat{H}_I(t)$ is the system-ancilla interaction, which we take of the von Neumann form $\hat{H}_I(t)=g(t)\hat{A}\hat{Q}$, with $g(t)$ the coupling strength. After each interaction, of duration $\delta t$, the momentum of the ancilla is measured. Tracing out the ancilla with the Kraus operator-sum representation, assuming $\langle \hat Q\rangle_\phi=0$ (no systematic back-action), and taking the limit $\delta t\to0$ with $\bar g^2\delta t$ finite, one obtains a quantum master equation (QME) of Lindblad form \cite{lindblad_generators_1976, gorini_completely_1976, CRESSER2006352, breuer_theory_2002},
\begin{equation}
\label{eq:linbladequation}
    \dot{\rho}(t)=-\frac{i}{\hbar}\left[\hat{H},\rho(t)\right]+\Gamma_z\left(\hat{A}\rho(t)\hat{A}-\frac{1}{2}\{\hat{A}^2,\rho(t)\}\right).
\end{equation}
The operator $\hat{A}$ acts as the jump operator, with rate $\Gamma_z=1/\tau_z$, where $\tau_z$ is the Zeno timescale,
\begin{equation}
\label{eq:tauz}
    \frac{1}{\tau_z}\equiv\frac{1}{\hbar^2}\lim_{\delta t\rightarrow0}\bar g^2\,\delta t\,\langle\hat Q^2\rangle_{\phi}\; ,
\end{equation}
and $\bar g$ is the mean coupling strength during the interval $\delta t$. A larger spread $\langle\hat Q^2\rangle_\phi$ of the ancilla position corresponds to a smaller spread of its momentum, i.e., to a more precise readout; $\tau_z$ is therefore proportional to the error in the indirect measurement of $\hat A$. When $\tau_z$ is large, the evolution of $\rho(t)$ is governed by $\hat{H}$ alone, as described by the Schrödinger-von Neumann equation. In the opposite limit, $\tau_z\to 0$, the dissipator dominates, the measurement removes the coherences between different eigenspaces of $\hat A$, and the Zeno evolution is recovered \cite{facchi_quantum_2002, zanardi_coherent_2014, popkov_effective_2018}.

The expectation value $\langle\hat O(t)\rangle=\mathrm{tr}\{\hat O\rho(t)\}$ obeys the adjoint master equation
\begin{equation}\label{Eq:Heisenberg-Langevin}
    \frac{d}{dt}\langle\hat O(t)\rangle=\frac{i}{\hbar}\langle[ \hat H,\hat O(t)]\rangle-\frac{1}{2\tau_z}\langle[\hat A,[\hat A, \hat O(t)]]\rangle.
\end{equation}

For the case under study, that is the time evolution of a single particle in a 1D potential $V(x)$, the probability density $p(x,t)$ of finding the particle in a given position $x$ at a time $t$ can be obtained as the expectation value of the position projector, $p(x,t)=\langle x|\rho(t)|x\rangle=\langle\hat\Pi_x(t)\rangle$. Its equation of motion, using \eqref{Eq:Heisenberg-Langevin}, is given by
\begin{equation}
\label{eq:opensystemcontinuity}
    \frac{dp}{dt}(x,t)=\frac{i}{\hbar}\langle[\hat H,\hat\Pi_x(t)]\rangle-\frac{1}{2\tau_z}\langle[\hat A,[\hat A,\hat\Pi_x(t)]]\rangle,
\end{equation}
which could be further simplified by including the fact that $[\hat V,\hat\Pi_x]=0$. The first term in the right hand side, when the state of the system is pure $|\psi\rangle$, can be directly identified with the probability current [Eq.~\eqref{eq:current}] from standard quantum mechanics,
\begin{align}
    \frac{i}{\hbar}\langle\psi|[\hat H,\hat\Pi_x(t)]|\psi\rangle=-\partial_xj(x,t).
\end{align}
For a mixed state the same holds with $j(x,t)=\frac{\hbar}{m}\operatorname{Im}[\partial_x\rho(x,x',t)]_{x'=x}$. This allows us to identify the second term as the source of probability we were looking for:
\begin{equation}\label{eq:S_open}
    \frac{dp}{dt}(x,t)+\partial_x j(x,t)=-\frac{1}{2\tau_z}\langle[\hat A,[\hat A,\hat\Pi_x(t)]]\rangle\equiv S(x,t).
\end{equation}

This source is the expectation value of the adjoint dissipator of the QME, so it depends on both the state and the measured observable.
In the Zeno limit it reduces to the source $S_V$ of Eq.~\eqref{eq:S_V} for the momentum measurement of Sec.~\ref{sec:momentummeasurement}, as shown in detail in Appendix~\ref{app:S-Sv}. Choosing the measured observable $\hat A=\hat\Pi_{\left[k_1,k_2\right]}\equiv\hat\Pi$, assuming $t\gg\tau_z$, and assuming the Zeno regime, in which the energy differences $\Delta E$ between states coupled by $(1-\hat\Pi)\hat V\hat\Pi$ satisfy $|\Delta E|\ll \hbar/(2\tau_z)$, the source becomes
\begin{equation}
    S(x,t)=\frac{2}{\hbar}\mathrm{Im}\{\langle x|\hat\Pi\hat V\hat\Pi\rho\hat\Pi|x\rangle\},
\end{equation}
which coincides with Eq.~\eqref{eq:S_V} for a pure state that remains in the measured momentum subspace. 

We have numerically evolved the system described in Sec.~\ref{sec:momentummeasurement} with the master equation Eq.~\eqref{eq:linbladequation}, taking the momentum projector as the measured observable $\hat A=\hat \Pi$ for different values of the Zeno timescale $\tau_z$ (see Appendix~\ref{app:numerics} for specific details about the implementation). Figure~\ref{fig:placeholder2} displays the evolution of the probability density $p(x,t)=\langle x|\rho(t)|x\rangle$ for three values of $\tau_z$.

For the smallest value, $\tau_z=0.01$, the dynamics is close to the projected one: the wavepacket initially stays at rest, then it disappears and reappears at the opposite side of the trap, and returns to its initial position with the period of the projected evolution. A weak diffuse background crossing the trap is also slightly visible. It corresponds to the fraction of the state that leaves the accepted momentum window, and that then evolves essentially freely.
For the largest value, $\tau_z=1$, the measurement is too weak to affect the dynamics. The wavepacket follows the classical-like oscillation of the unprojected evolution of Figure~\ref{fig:figure1}, crossing the centre of the trap and reaching the opposite point around the end of the time window.
At the intermediate value, $\tau_z=0.1$, both mechanisms coexist. Most of the density leaves the initial position and crosses the centre of the trap as a broad packet, while a smaller fraction is transferred non-locally and briefly appears at the opposite side, at the same time as in the projected evolution.

\begin{figure}[b]
    \centering
    \includegraphics[width=0.99\linewidth]{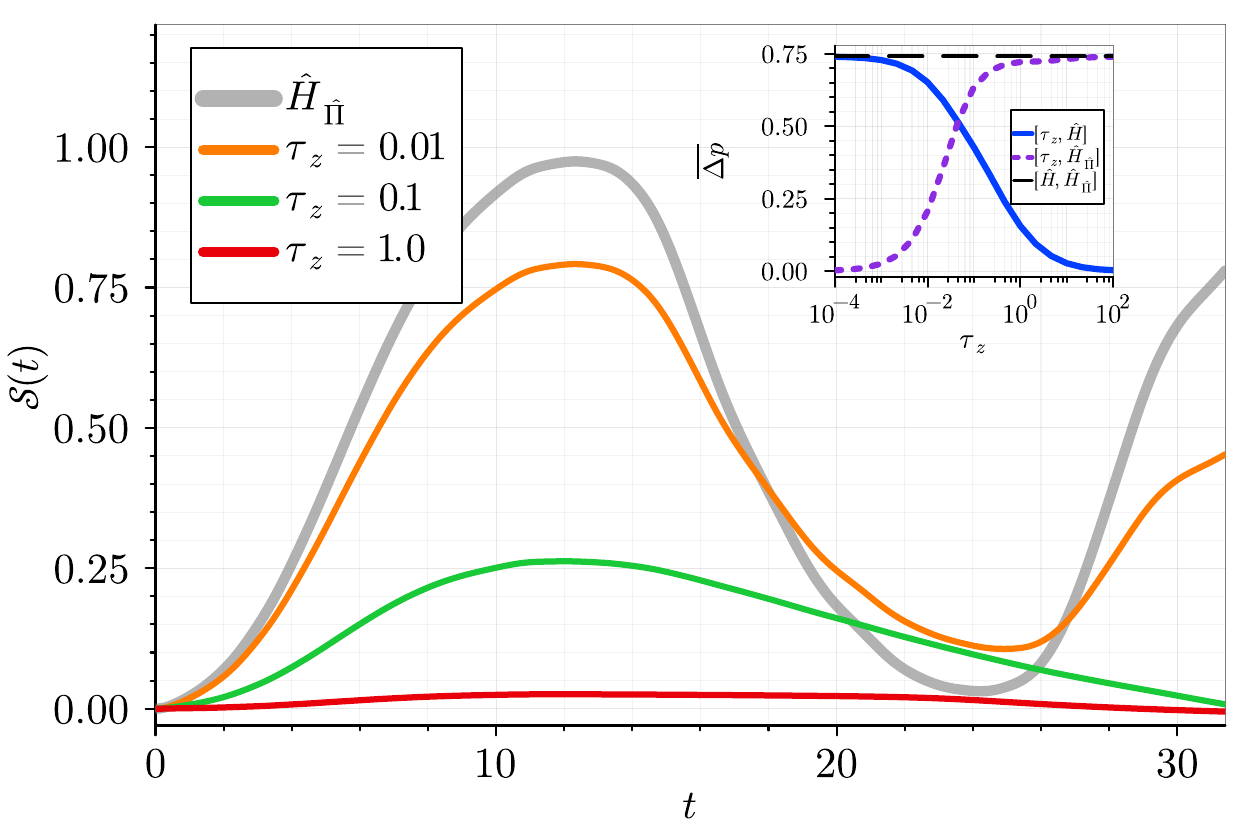}
    \caption{Integrated source term $\mathcal{S}[\tau_z](t)$ [Eq.~\eqref{eq:continuityintegrated3} with the source $S(x,t)$ of Eq.~\eqref{eq:S_open}] as a function of time for different values of $\tau_z$. The projected evolution, $\mathcal{S}_V[\hat H_{\hat\Pi}](t)$, is shown in light grey for comparison. Inset: spacetime distance $\overline{\Delta p}$, Eq.~\eqref{eq:densitysimilarity}, between the indirect-monitoring densities and the unprojected ($\hat H$) and projected ($\hat H_{\hat\Pi}$) evolutions, as a function of $\tau_z$; the dashed black line marks $\overline{\Delta p}[\hat H,\hat H_{\hat\Pi}]$.}
    \label{fig:sourceterms3}
\end{figure}

This picture is quantified by the integrated source term $\mathcal{S}[\tau_z](t)$, defined as in Eq.~\eqref{eq:continuityintegrated3} but with the source $S(x,t)$ of Eq.~\eqref{eq:S_open}. It is shown in Figure~\ref{fig:sourceterms3} together with $\mathcal{S}_V[\hat H_{\hat\Pi}](t)$ for the projected evolution. Two features stand out. First, for all values of $\tau_z$ the first maximum of the integrated source occurs at the same time: the non-local transfer is synchronized with the projected dynamics, and only its amplitude depends on the measurement strength.
Second, the amplitude decreases monotonically with increasing $\tau_z$, and the remaining density change is carried by the usual local current through the centre of the trap.
Moreover, for $\tau_z=0.1$ the integrated source decays after the first maximum instead of oscillating: the state progressively decoheres and loses its projected character, so the return transfer is absent. For $\tau_z=0.01$ the oscillation is preserved, but with a smaller amplitude than for direct projective measurements.

To quantify how close the two descriptions of Zeno dynamics, direct projective measurements and indirect continuous monitoring, are, we define the spacetime distance between two probability densities as
\begin{equation}
\label{eq:densitysimilarity}
    \overline{\Delta p}[\cdot, *] = \frac{1}{2T}\int_{0}^T \mathrm{d}t \int_{-\infty}^{\infty} \mathrm{d}x \;\big|p[\cdot](x,t) - p[*](x, t)\big|\; ,
\end{equation}
where $T$ is the length of the compared time interval and $[\cdot, *]$ label the evolution schemes: the closed system under the projected or unprojected Hamiltonian, or indirect continuous monitoring with a given $\tau_z$. This quantity is the time average of the total variation distance between the two densities. For normalized distributions it is bounded, $\overline{\Delta p}\in[0,1]$. It vanishes only for identical densities, and it reaches $\overline{\Delta p}=1$ only when the two densities have disjoint supports at all times in the interval.

The inset of Figure~\ref{fig:sourceterms3} shows $\overline{\Delta p}$ between indirect monitoring and the projected and unprojected evolutions as a function of $\tau_z$, with the distance between the projected and unprojected evolutions $\overline{\Delta p}[\hat H,\hat H_{\hat\Pi}] = 0.741$ as reference. For $\tau_z\lesssim10^{-3}$, indirect monitoring is indistinguishable from the projected evolution, $\overline{\Delta p}[\tau_z,\hat H_{\hat\Pi}]\to0$. For $\tau_z\gtrsim10$, it coincides with the unprojected one, $\overline{\Delta p}[\tau_z,\hat H]\to0$. The crossover between the two regimes spans roughly two orders of magnitude, $10^{-2}\lesssim\tau_z\lesssim1$, and the two curves cross around $\tau_z\sim10^{-1}$. 
The lower edge of this crossover is consistent with the Zeno-regime condition $\tau_z\ll\hbar/(2V_0)=0.05$, estimated from well of Sec.~\ref{sec:momentummeasurement} where $\Delta E\sim V_0$.

In the crossover region neither limit describes the dynamics, and local transport and non-local transfer coexist, as observed in Figure~\ref{fig:placeholder2}. Continuous indirect monitoring thus provides a controlled interpolation between free and Zeno dynamics, with $\tau_z$ setting the relative weight of the local current and the non-local source in the continuity equation and recovering both limits in the asymptotic case.

\section{Source term discussion}
\label{sec:sourcesink}

\begin{figure}[tb]
    \centering
    \includegraphics[width=0.99\linewidth]{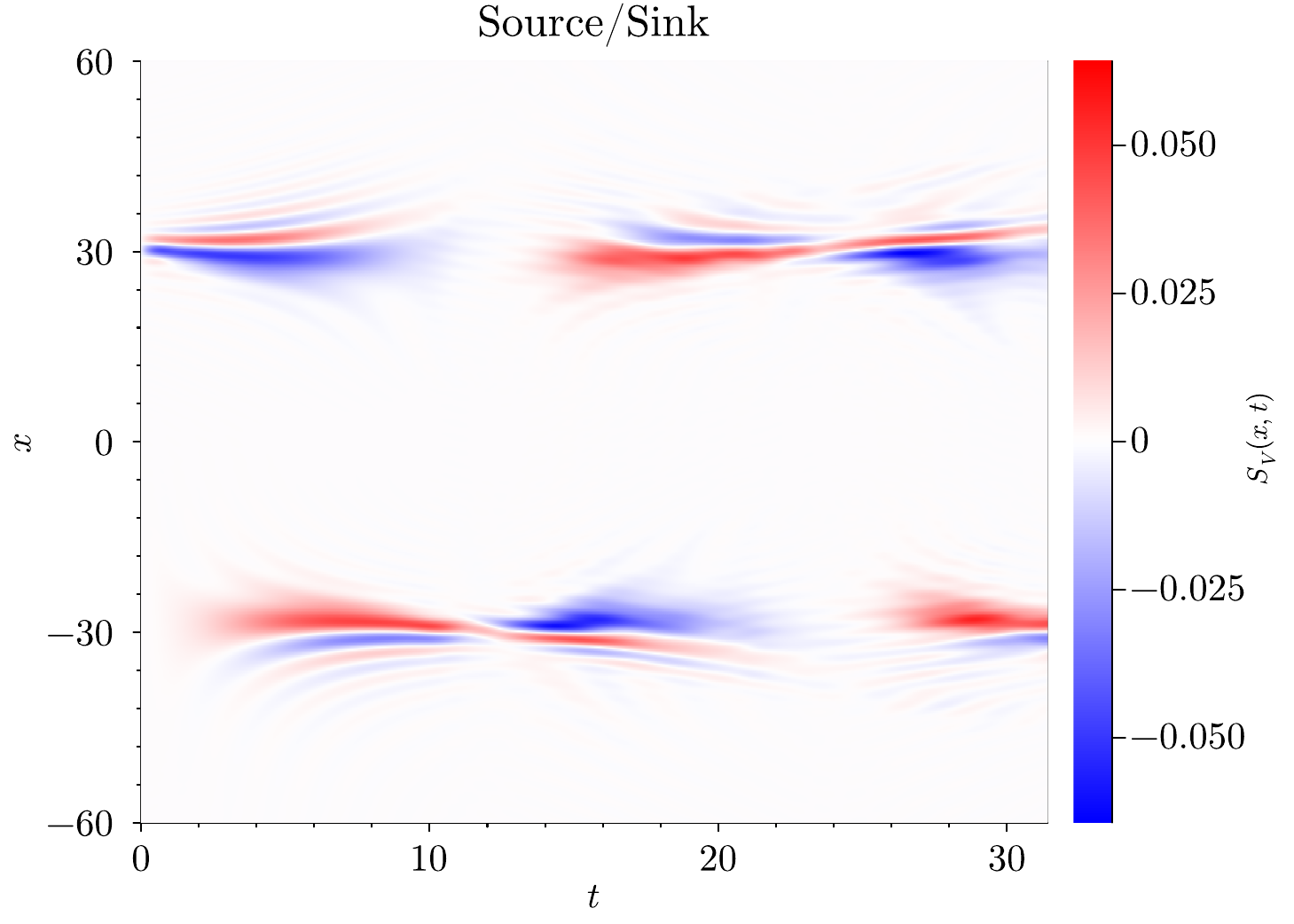}
    \caption{Source/sink term $S_V(x,t)$ of Eq.~\eqref{eq:S_V} for the momentum-measured setup of Sec.~\ref{sec:momentummeasurement} ($x_0=30$, $V_0=10$, $k\in[-\sqrt{2}, \sqrt{2}]$). Red (blue) regions correspond to sources (sinks).}
    \label{fig:teletransport4}
\end{figure}

In this section we analyze the spatial structure of the source/sink term $S_V(x,t)$, Eq.~\eqref{eq:S_V}, under momentum projective measurements for two different systems. The first case recovers the configuration of Sec.~\ref{sec:momentummeasurement}, shown in Figure~\ref{fig:teletransport4}. Two features stand out. First, $S_V$ integrates to zero at every instant, so the norm is conserved through the exact compensation of source and sink regions. Second, $S_V$ plays two different roles. On large scales, a sink at one turning point of the well, $x\approx\pm x_0$, is paired with a source at the opposite one, transferring probability across the trap through the non-local current $J_V$ of Eq.~\eqref{eq:J_V}, without flowing through the centre. On small scales, narrow alternating positive and negative stripes appear at each turning point. Each source–sink pair adjacent in $x$ acts as an effective local current that counteracts the displacement and spreading induced by the potential, keeping the wavepacket at a fixed position and with a constant width while it is transferred.

\begin{figure}[tb]
    \centering
    \includegraphics[width=0.99\linewidth]{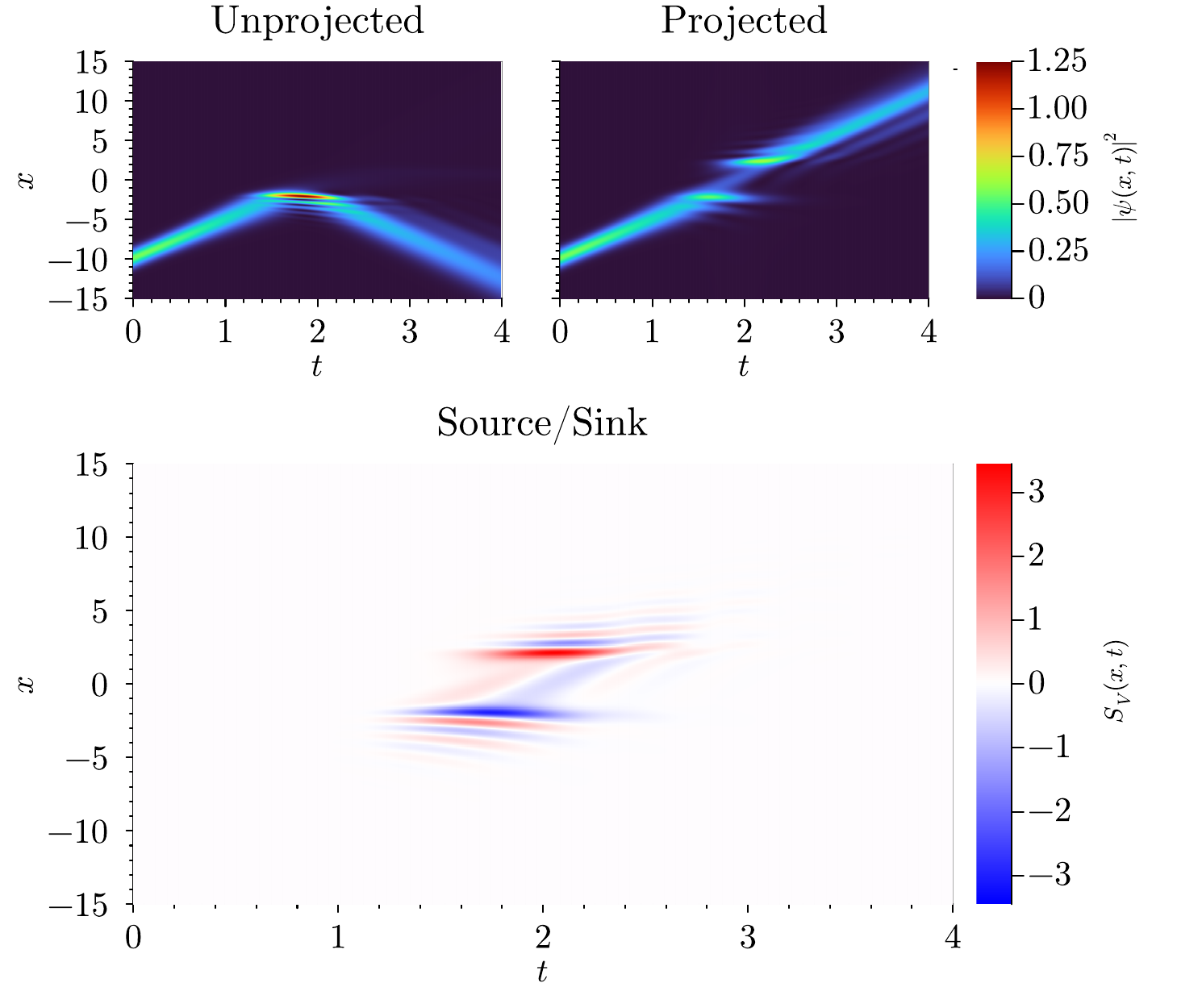}
    \caption{Evolution of the tunneling setup ($x_0=-10$, $V_0=20$, $x_b=2$, $k\in[0,\infty)$) under the unprojected and projected Hamiltonians. Top panels: density $|\psi(x,t)|^2$. Bottom panel: source/sink term $S_V(x,t)$ of Eq.~\eqref{eq:S_V}, with red (blue) regions corresponding to sources (sinks).}
    \label{fig:tunnel4}
\end{figure}

As a second example we have chosen the enhanced tunneling scheme from Ref.~\cite{porras_enhanced_2022}, with initial wavefunction $\psi(x, t=0)=(1/\pi)^{1/4}\exp\left[-(x-x_0)^2/2 + ik_0 x\right]$ and potential barrier $V(x)=V_0 / [1 + (x/x_b)^{10}]$, in the same units $\hbar=m=1$ and $x_0=-10$, $k_0=5$, $V_0=20$, $x_b=2$. The accepted momentum range in this case is the positive half-line $k\in[0, \infty)$, so that under $\hat H_{\hat\Pi}$ the wavefunction keeps a positive momentum in the continuous-measurement limit. The density dynamics of the unprojected and projected evolutions are shown in the top panels of Figure~\ref{fig:tunnel4}. In this case the free-moving wavefunction interacts with a strong repulsive barrier, and while it is reflected in the usual dynamics, the measurement scheme forces the wavefunction to tunnel across the barrier and appear at the opposite side. A small fraction of the density distribution penetrates inside the repulsive barrier in the latter.

The bottom panel of Figure~\ref{fig:tunnel4} displays the corresponding source/sink distribution. In this case there is a single transfer event, and the source and sink regions do not show the temporal symmetry of the previous example. The sink appears at the classical turning point on the incoming side, $x\approx -x_t$, with $V(\pm x_t)=\frac{\hbar^2 k_0^2}{2m}$, where the wavepacket would be reflected in the unprojected dynamics, while the source appears at the mirror point $x\approx x_t$ on the outgoing side, where the potential takes the same value. As in the other setup, probability is thus transferred between points of equal potential energy, consistent with the conservation of $\langle\hat H_{\hat\Pi}\rangle$. The weak density observed inside the barrier coincides with low-amplitude source and sink contributions in that region, indicating that it is generated and latter removed by $S_V$ rather than flowing in from the edges of the barrier, while the probability current flow through the central point of the system remains negligible.

\section{Conclusions}
\label{sec:conclusions}

We have derived the probability continuity equation for a quantum system under continuous projective measurements, using the effective Zeno Hamiltonian $\hat H_{\hat\Pi}$. The local form of probability conservation is generally modified. The projector introduces boundary terms when it is discontinuous, and source/sink terms when it does not commute with the potential. The latter produces a source term $S_V$ which transfers probability directly between distant points.

Using the indirect continuous monitoring framework, where an ancillary particle becomes entangled with the system by interaction and measured repeatedly, allows one to define a QME from which we can obtain a compatible source term with that obtained previously. The Zeno timescale $\tau_z$ enables the interpolation between free evolution, $\tau_z\to\infty$, and the ideal Zeno limit, $\tau_z\to0$, giving a description of realistic measurements of finite strength. The contribution of the source term to the dynamics is presented as a function of this time scale.

The numerical examples show that the non-local transfer connects points of equal potential energy, and that the source term provides a unified description of apparently different measurement-induced effects.

These results identify the modified continuity equation as a practical tool for analyzing and designing measurement-based control of quantum transport, in the spirit of measurement-driven shortcuts \cite{hacohen-gourgy_incoherent_2018, lewalle_optimal_2024, campo_shortcuts_2026}. Natural extensions include time-dependent projectors and  higher-dimensional and many-body systems, where non-local currents may affect transport and correlations.

\begin{acknowledgments}
We thank Albert Trullols Puigcerver and ManBoQu group for interesting discussions.
This project is funded by Grant PID2023-147475NB-I00 funded by  MICIU/AEI/10.13039/501100011033 and FEDER, UE,
by Grant No. 2025-SGR-00478 
from Generalitat de Catalunya, and by grant CEX2024-001451-M funded by MICIU/AEI/10.13039/501100011033.
E. S.-L. acknowledges support from the 2025 FI STEP 00056 predoctoral grant of the Departament de Recerca i Universitats of the Generalitat de Catalunya, managed by AGAUR (10.13039/501100003030) and co-financed by the European Social Fund Plus (ESF+). 
H. B.-M. acknowledges support from the FPI Grant PRE2022-104397 funded by MICIU/AEI/10.13039/501100011033 and by ESF+. 

The AI model Claude Opus 5.5 (Anthropic) was used to assist in checking the analytical derivations, notation consistency, academic writing and literature search, and to improve the efficiency (reducing execution time while maintaining precision) of the authors' numerical codes for solving Eq.~\eqref{eq:linbladequation}. The authors reviewed all output and take full responsibility for the content.

E. S.-L. and H. B.-M. contributed equally to this work.

\end{acknowledgments}

\section*{Data availability}

The data and codes supporting the findings of this study are available from the authors upon reasonable request.

\appendix

\section{Derivation of the Quantum Zeno effect}
\label{app:zeno}

In this appendix we recall the standard argument for the quantum Zeno effect \cite{misra_zenos_1977}, the proof that for very fast projection measurements the system's evolution is confined to the subspace defined by the accepted outcome.
Consider a quantum system prepared in an initial state $|\psi_0\rangle$ which lies within a subspace defined by the projection operator $\hat{\Pi}$. We wish to determine the probability that the system remains in this subspace after a total time $T$, given that we perform $N$ projective measurements using $\hat{\Pi}$ at intervals of $\delta t = T/N$. For simplicity we take a one-dimensional subspace, $\hat\Pi=|\psi_0\rangle\langle\psi_0|$.
The time evolution of the system is governed by the unitary operator $\hat{U}(t) = e^{-i\hat{H}t/\hbar}$. For a single short interval $\delta t$, we expand the evolution operator to the second order in $\delta t$:
\begin{equation}
    \hat{U}(\delta t) \approx \mathbb{I} - \frac{i}{\hbar}\hat{H}\delta t - \frac{1}{2\hbar^2}\hat{H}^2 (\delta t)^2\; .
\end{equation}

The probability amplitude to find the system in the initial state $|\psi_0\rangle$ after one interval $\delta t$ is
\begin{equation}
    A(\delta t) = \langle \psi_0 | \hat{\Pi} \hat{U}(\delta t) | \psi_0 \rangle \; ,
\end{equation}
where we used $\hat{\Pi}|\psi_0\rangle = |\psi_0\rangle$. Let $\langle \hat{H} \rangle = \langle \psi_0 | \hat{H} | \psi_0 \rangle$ and $\langle \hat{H}^2 \rangle = \langle \psi_0 | \hat{H}^2 | \psi_0 \rangle$.
The probability $P(\delta t)$ of finding the system in $|\psi_0\rangle$ again after one interval is
\begin{equation}
    P(\delta t) = |A(\delta t)|^2 \approx \left| 1 - \frac{i}{\hbar}\langle \hat{H} \rangle \delta t - \frac{1}{2\hbar^2}\langle \hat{H}^2 \rangle (\delta t)^2 \right|^2\; .
\end{equation}
Retaining only terms up to order $(\delta t)^2$ and identifying the variance of the Hamiltonian the survival probability reads
\begin{equation}
    P(\delta t) \approx 1 - \frac{(\Delta \hat{H})^2}{\hbar^2} (\delta t)^2 \; .
\end{equation}

If we perform $N$ measurements over the total time $T$, such that $\delta t = T/N$, the probability that the system survives all $N$ measurements is:
\begin{equation}
    P(T) = [P(\delta t)]^N \approx \left[ 1 - \frac{(\Delta \hat{H})^2}{\hbar^2} \left( \frac{T}{N} \right)^2 \right]^N
\end{equation}
For large $N$,
\begin{equation}
    P(T)\approx\exp\left(-\frac{(\Delta \hat{H})^2T^2}{\hbar^2 N}\right)\xrightarrow{N\to\infty}1\; .
\end{equation}

Thus, the probability of the system leaving the subspace $\hat{\Pi}$ vanishes, the system's wavefunction is ``trapped" in the accepted outcome subspace. 

\section{Numerical methods}
\label{app:numerics}

All simulations were carried out in Julia~\cite{bezanson_julia_2017}, in units $\hbar=m=1$. The parameters are summarized in Table~\ref{tab:numerics}.

\paragraph*{Discretization.}
The wavefunction is represented on a uniform grid of $N=2^{10}$ points $x_j\in[-L,L]$, with spacing $\Delta x=2L/(N-1)$. The kinetic energy is discretized with second-order central differences, $T_{j,j\pm1}=-1/(2\Delta x^2)$. For the potential well, the kinetic matrix has no wrap-around terms, which amounts to hard walls at $x=\pm L$; for the tunneling setup we use periodic boundary conditions. In both cases the density at the edges of the box remains negligible during the simulated time.

\paragraph*{Momentum projector.}
The projector is built from the discrete plane waves $\phi_n(x_j)=e^{2\pi i n (j-1)/N}/\sqrt N$, with wave numbers $k_n=2\pi n/(N\Delta x)$, as $\hat\Pi=\sum_{n\in\mathcal{A}}\phi_n\phi_n^\dagger$. For the well, $\mathcal{A}=\{n:|n|\le45\}$, i.e., $|k|\le k_c$ with $k_c=\sqrt2$, twice the momentum width of the initial Gaussian, which gives a projector of rank $91$. For the tunneling setup, $\mathcal{A}=\{n:0\le n<N/2\}$, i.e., $0\le k<\pi/\Delta x$. The discrete plane waves are eigenvectors of the periodic finite-difference Laplacian. The initial Gaussian $\phi_0$ is projected and renormalized, $\psi_0=\hat\Pi\phi_0/\|\hat\Pi\phi_0\|$, with $\int|\psi_0|^2dx=1$ evaluated with the trapezoidal rule.

\paragraph*{Closed-system evolution.}
The evolutions under $\hat H$ and under $\hat H_{\hat\Pi}=\hat\Pi\hat H\hat\Pi$ are computed by applying the matrix exponential $e^{-i\hat Ht}$ to $\psi_0$ with an adaptive Krylov-subspace method~\cite{saad_analysis_1992, hochbruck_krylov_1997}, as implemented in ExponentialUtilities.jl, with tolerance $10^{-10}$.

\paragraph*{Master equation.}
Equation~\eqref{eq:linbladequation} with $\hat A=\hat\Pi$ and $\rho(0)=|\psi_0\rangle\langle\psi_0|$ is integrated as an $N\times N$ matrix equation with the adaptive explicit Runge--Kutta 5(4) scheme of Tsitouras~\cite{tsitouras_runge_2011} from DifferentialEquations.jl~\cite{rackauckas_differentialequations_2017}, with relative and absolute tolerances $10^{-6}$. At every output time we store $p(x_j,t)=\rho_{jj}$, the lattice divergence of the current, $-\partial_x j\to i[\rho\hat H-\hat H\rho]_{jj}$, and the source, $S\to\tau_z^{-1}[\hat\Pi\rho\hat\Pi-\tfrac12(\hat\Pi\rho+\rho\hat\Pi)]_{jj}$, so that the discrete continuity equation $\dot\rho_{jj}=-\partial_xj+S$ holds exactly on the grid.

\paragraph*{Post-processing.}
For the closed evolutions, the current is computed with central differences, $j(x_j)=\operatorname{Im}[\psi_j^*(\psi_{j+1}-\psi_{j-1})/2\Delta x]$, and the source of Eq.~\eqref{eq:S_V} as $S_V(x_j)=2\operatorname{Im}[\psi_j^*(\hat\Pi\hat V\hat\Pi\psi)_j]$. Since $N$ is even, the point labelled $x=0$ in Eqs.~\eqref{eq:continuityintegrated}--\eqref{eq:continuityintegrated3} is the grid point $x_{N/2}=-\Delta x/2$. Spatial integrals over the negative half-line are evaluated with the trapezoidal rule up to this point, and time integrals with the cumulative trapezoidal rule on the output grid. The distance of Eq.~\eqref{eq:densitysimilarity} is evaluated with a Riemann sum in $x$ and the trapezoidal rule in $t$.

\begin{table}[ht]
\caption{Numerical parameters ($\hbar=m=1$).}
\label{tab:numerics}
\begin{ruledtabular}
\begin{tabular}{lcc}
 & Potential well & Tunneling \\
\hline
Box $[-L,L]$ & $L=100$ & $L=30$ \\
Grid points $N$ & $2^{10}$ & $2^{10}$ \\
$\Delta x$ & $0.196$ & $0.059$ \\
Boundary conditions & hard walls & periodic \\
Accepted wave numbers & $|k|\le\sqrt2$ & $0\le k<\pi/\Delta x$ \\
Output step $\Delta t$ & $10^{-3}$ & $10^{-3}$ \\
$t_{\max}$ & $10\pi$ & $4$ \\
Krylov tolerance & $10^{-10}$ & $10^{-10}$ \\
Master equation tolerances & $10^{-6}$ & --- \\
\end{tabular}
\end{ruledtabular}
\end{table}

\section{Source term for a measurement in momentum space from the indirect continuous monitoring}\label{app:S-Sv}

Here we show that the source $S(x,t)$ of Eq.~\eqref{eq:S_open} reduces to $S_V(x,t)$ of Eq.~\eqref{eq:S_V} in the Zeno regime. The measured observable is the projector onto the momentum interval, $\hat A= K\equiv\hat\Pi_{[k_1,k_2]}$, with $K^2=K$; the complementary projector $\bar K=\mathbb{I}-K$ satisfies $K\bar K=0$. The expectation value of the double commutator can be expressed as
\begin{equation}
    \langle[K,[K,\hat\Pi_x(t)]]\rangle=2\mathrm{Re}\{\langle x|\bar K\rho(t)K|x\rangle\}.
\end{equation}
This projection of $\rho$ in the right-hand side corresponds to the coherence terms between the states in the $K$-subspace and those out of the subspace. The time evolution of this coherence is determined by the QME, Eq.~\eqref{eq:linbladequation}. Using the notation $\sigma(t)\equiv\bar K\rho(t)K$, 
\begin{equation}
    \dot{\sigma}(t)=-\frac{i}{\hbar}\left(\hat{W}\rho_{\rm in}-\rho_{\rm out}\hat{W}+ \hat{H}_{\rm out}\sigma-\sigma\hat{H}_{\rm in}\right)-\frac{\sigma}{2\tau_z},
\end{equation}
where $K(\cdot)K=(\cdot)_{\rm in}$, $\bar K(\cdot)\bar K=(\cdot)_{\rm out}$ and $\hat W\equiv\bar K\hat H K$. In fact, the only contribution from $\hat H$ to $\hat W$ corresponds to the potential $\hat V$, as the kinetic term commutes with $K$. The different terms in the evolution of $\sigma(t)$ contribute as a coherent driving (the contributions with $\rho_{\rm in/out}$),
a phase rotation (contributions inside the parenthesis with $\sigma$) and the last term corresponds to a decay at a rate $\Gamma=(2\tau_z)^{-1}$. The indirect measurement is producing a loss of coherence between the two subspaces under consideration.
For completeness, the equations for $\rho_{\rm{in/out}}$ are
\begin{align}
    \dot{\rho}_{\rm in}&=-\frac{i}{\hbar}[\hat H_{\rm in},\rho_{\rm in}]-\frac{i}{\hbar}(\hat W^{\dagger}\sigma-\sigma^{\dagger}\hat W),\label{Eq:rho_in}\\
    \dot{\rho}_{\rm out}&=-\frac{i}{\hbar}[\hat H_{\rm out},\rho_{\rm out}]-\frac{i}{\hbar}(\hat W\sigma^{\dagger}-\sigma\hat W^{\dagger}).\label{Eq:rho_out}    
\end{align}

We denote those states belonging to the $K$-subspace with Latin indices, fulfilling that $\hat H_{\rm in}|a\rangle=h_a|a\rangle$, and the states in the complementary subspace with Greek indices, fulfilling $\hat H_{\rm out}|\beta\rangle=h_{\beta}|\beta\rangle$. Thus, the equation of motion of the matrix element $\langle\beta|\sigma(t)|a\rangle\equiv\sigma_{\beta a}(t)$ is
\begin{equation}\label{Eq:sigma_dot}
    \dot\sigma_{\beta a} = \left(i\omega_{\beta a}-\Gamma\right)\sigma_{\beta a}-\frac{i}{\hbar}\sum_{c\in K}W_{\beta c}\rho_{ca}+\frac{i}{\hbar}\sum_{\gamma\in\bar K}W_{\gamma a}\rho_{\beta \gamma},
\end{equation}
where $\omega_{ij}\equiv(h_j-h_i)/\hbar$ and $\omega\equiv\omega_{\beta a}$. This inhomogeneous first order differential equation has the solution
\begin{align}\label{Eq:sigma_integral}
    \sigma_{\beta a}(t)=&e^{(i\omega-\Gamma)t}\sigma_{\beta a}(0)\nonumber\\
    &-\frac{i}{\hbar}\sum_cW_{\beta c}\int_0^t dt'e^{(i\omega-\Gamma)(t-t')}\rho_{ca}(t')\nonumber\\
    &+\frac{i}{\hbar}\sum_{\gamma}W_{\gamma a}\int_0^t dt'e^{(i\omega-\Gamma)(t-t')}\rho_{\beta\gamma}(t').
\end{align}
Given the initial condition $\sigma_{\beta a}(0)=0$ the first term vanishes and only the integrals over the matrix elements inside and outside the $K$-subspace will contribute. Writing explicitly the time dependent phase coming from the commutators in \eqref{Eq:rho_in} and \eqref{Eq:rho_out},
\begin{align}
    \sigma_{\beta a}(t)=&-\frac{i}{\hbar}\sum_c W_{\beta c}e^{i\omega_{ca}t}\int_0^t dt'e^{(i\Delta_{ca}-\Gamma)(t-t')}\tilde\rho_{ca}(t')\nonumber\\
    &+\frac{i}{\hbar}\sum_\gamma W_{\gamma a}e^{i\omega_{\beta\gamma}t}\int_0^t dt'e^{(i\Delta_{\beta\gamma}-\Gamma)(t-t')}\tilde\rho_{\beta\gamma}(t').
\end{align}
where $\tilde\rho$ indicates the corresponding matrix element without the extracted phase and $\Delta_{ca(\beta\gamma)}\equiv\omega-\omega_{ca(\beta\gamma)}$. Considering just the first integral (the second one will be treated in the same fashion), after integration by parts,
\begin{align}\label{Eq:integration_by_parts}
    \int_0^tdt'e^{(i\Delta_{ca}-\Gamma)(t-t')}\tilde\rho_{ca}(t')&=\frac{\tilde{\rho}_{ca}(t)-e^{(i\Delta_{ca}-\Gamma)t}\tilde\rho_{ca}(0)}{\Gamma - i\Delta_{ca} }\nonumber\\
    &-\int_{0}^tdt'\frac{e^{(i\Delta_{ca}-\Gamma)(t-t')}}{\Gamma - i\Delta_{ca} }\dot{\tilde\rho}_{ca}(t'),
\end{align}
where the second integral has a contribution of order $\mathcal{O}(\tau_z^3)$, compared to the first term of order $\mathcal{O}(\tau_z)$. Indeed, Eq.~\eqref{Eq:sigma_dot} implies the bound
\begin{equation}
    \|\sigma(t)\|\leq\frac{2\|\hat W\|}{\hbar\Gamma},
\end{equation}
where $\|\hat W\|\equiv\sup_{\||\psi\rangle\|=1}\sqrt{\langle\psi|\hat W^{\dagger}\hat W|\psi\rangle}$ is the norm of the operator $\hat{W}$. From \eqref{Eq:rho_in} and \eqref{Eq:rho_out}, their derivatives are proportional to the size of the coherence, so the second integral in the right-hand side of \eqref{Eq:integration_by_parts} can be bounded by
\begin{multline}
    \left|\int_{0}^tdt'\frac{e^{(i\Delta_{ca}-\Gamma)(t-t')}}{i\Delta_{ca}-\Gamma}\dot{\tilde\rho}_{ca}(t')\right|\\
    \leq\frac{2\|W\|\|\sigma\|}{\hbar\Gamma\sqrt{\Delta_{ca}^2+\Gamma^2}}\leq\frac{4\|W\|^2}{\hbar^2\Gamma^3}.
\end{multline}
Thus, the expression of the coherence terms can be expressed as
\begin{equation}
    \sigma_{\beta a}=-\frac{i}{\hbar}\sum_c\frac{W_{\beta c}\rho_{ca}(t)}{\Gamma - i\Delta_{ca}}+\frac{i}{\hbar}\sum_{\gamma}\frac{W_{\gamma a}\rho_{\beta \gamma}(t)}{\Gamma - i\Delta_{\beta\gamma}},
\end{equation}
under the assumption of $t\gg\tau_z$ (dropping the transient terms proportional to $\rho(0)$). Imposing that we are in the Zeno regime, where $\Gamma\gg\Delta_{ij(\alpha\beta)},\forall i,j,\alpha,\beta$,
\begin{equation}
\label{eq:sigma_zeno}
    \sigma(t)=-\frac{i}{\hbar\Gamma}\left(\hat W\rho_{\rm in}(t)-\rho_{\rm out}(t)\hat W\right),
\end{equation}
meaning that the source term $S(x,t)$ is
\begin{equation}
    S(x,t)=-\frac{1}{\tau_z}\mathrm{Re}\{\langle x|\sigma|x\rangle\}=-\frac{2}{\hbar}\mathrm{Im}\{\langle x|\hat W\rho_{\rm in}-\rho_{\rm out}\hat{W}|x\rangle\}
\end{equation}

Inserting Eq.~\eqref{eq:sigma_zeno} into Eq.~\eqref{Eq:rho_out} shows that population leaks out of the $K$-subspace at the rate $(4\tau_z/\hbar^2)\,\mathrm{tr}\{\hat W\rho_{\rm in}\hat W^\dagger\}$, which vanishes in the Zeno limit; we therefore neglect the $\rho_{\rm out}$ term. Using $\hat{W}=\bar K\hat VK=\hat VK-K\hat V K$ and $K\rho_{\rm in}=\rho_{\rm in}$, the first contribution, $\langle x|\hat V\rho_{\rm in}|x\rangle=V(x)\langle x|\rho_{\rm in}|x\rangle$, is real because the potential is real and diagonal in position. Hence $\mathrm{Im}\{\langle x|\hat W\rho_{\rm in}|x\rangle\}=-\mathrm{Im}\{\langle x|K\hat VK\rho_{\rm in}|x\rangle\}$ and
\begin{equation}
    S(x,t)=\frac{2}{\hbar}\mathrm{Im}\{\langle{x}|K\hat VK\rho_{\rm{in}}|{x}\rangle\}.
\end{equation}
For a pure state in the measured subspace, $\rho_{\rm in}=|\psi\rangle\langle\psi|$, this is exactly $S_V(x,t)$ of Eq.~\eqref{eq:S_V}. \\

\bibliographystyle{apsrev4-2}
\bibliography{referencias2}

\end{document}